\documentclass[twocolumn,superscriptaddress,nofootinbib]{revtex4-1}
\usepackage{mathptmx}
\usepackage{amsthm}
\usepackage{amsmath}
\usepackage{bm}
\usepackage{xcolor}
\usepackage{graphicx}

\usepackage{hyperref}

\usepackage{placeins}
\usepackage[T1]{fontenc}
\usepackage{newtxmath}

\begin{document}
\title{The outbreak size in SIR-type models scales as $1-1/R_0^2$}

\author{
    Benjamin F. Maier
}
\homepage{https://benmaier.org}
\affiliation{PyMC Labs, \href{https://www.pymc-labs.com}{www.pymc-labs.com}}

\begin{abstract}
The final size of an epidemic outbreak in susceptible-infected-recovered (SIR) models is given by the solution of a transcendental equation, for which Kermack and McKendrick derived an approximation that is only valid close to the epidemic threshold. Here, we show that this equation can be expressed in terms of a logarithmic mean, so that classical inequalities between means yield closed-form bounds on the outbreak size $\Omega$ as a function of the basic reproduction number $R_0$. The simplest of them is the lower bound $\Omega=1-1/R_0^2$, which comes with a maximum relative error of 6\% for any $R_0>1$, while sharper inequalities confine the outbreak size to an interval whose width is about 1\% of its value. Based on the simplest bound, we find that the relative reduction in outbreak size is given by $(R_0^2-R_e^2)/[R_e^2(R_0^2-1)]$ when the reproduction number is decreased from $R_0$ to $R_e$, for instance, due to mitigation measures. This heuristic is accurate to within three percentage points for $R_0\leq5$. We demonstrate that it remains accurate for a more complex, COVID-19-like disease model in an age-structured population that was calibrated with contact data of eight countries, where it slightly underestimates the reduction, which means that mitigation measures would be at least as effective as predicted. Using the same approximations of the logarithm, we further obtain closed-form solutions for the temporal evolution of an outbreak that yield the time of maximum prevalence with a relative error below 0.2\%. Our results may be useful for quick first estimates in rapidly evolving situations.
\end{abstract}

\maketitle

\section{Introduction}

In 1927, Kermack and McKendrick introduced their theory to quantify the dynamics of epidemic outbreaks \cite{kermack_contributions_1927}. As a special case, they devised what is now typically referred to as the SIR model. This framework tracks the number of susceptible (S), infectious (I), and recovered (R) individuals in a closed system of constant size where encounters between an infectious and a susceptible individual may result in an infection and the infectious individuals may spontaneously be removed from the process. Due to its simplicity, this model has been widely adopted to analyze a variety of outbreaks, be it in its original form, or as a starting point from which more complicated models have been built for outbreak-tailored analyses \cite{keeling_modeling_2011}, in recent years very prominently for the COVID-19 pandemic \cite{maier_effective_2020,maier_modeling_2023,estrada_covid-19_2020}.

An important insight of their theory was that epidemics do not necessarily affect the whole population but approach a lower-valued final size. This outbreak size is given by the solution of the ``final size equation'' and is valid for all SIR-like models, i.e.\ for arbitrary infectiousness profiles of infected individuals in a well-mixed population \cite{kermack_contributions_1927,diekmann_mathematical_2000,ma_generality_2006}. The equation has no solution in terms of elementary functions. It can be solved numerically or expressed by means of the Lambert $W$ function \cite{corless_lambert_1996}, and approximations exist, notably an upper bound that approaches the true solution for larger values of the basic reproduction number $R_0$. However, many diseases are associated with lower values of $R_0$ \cite{keeling_modeling_2011}. Kermack and McKendrick derived an analytical lower bound for $R_0-1\ll 1$ which diverges from the true solution rather quickly, however.

In moments of crisis, temporal and expert resources may be scarce. While detailed numerical methods exist to accurately estimate or compute exactly the final outbreak size for arbitrarily complex models \cite{keeling_modeling_2011,miller_note_2012}, simple rule-of-thumb solutions provide quick, practical estimates of key epidemiological observables and do not require the expertise necessary for the former. Such approximations can therefore offer immediate insights into critical questions, serving as a valuable first step before more detailed analyses may refine the estimates.

Here, we show that the final-size equation is equivalent to a statement about the logarithmic mean of unity and the final fraction of susceptibles, which allows us to derive simple, closed-form lower and upper bounds on the final outbreak size in SIR-type models from classical inequalities between means, as well as an estimate of its expected reduction when mitigation measures lead to a decrease in the reproduction number. We further derive closed-form approximations of the temporal evolution of an outbreak in the basic SIR model, which include accurate estimates of the time of peak prevalence. Comparing our results to a more complex, COVID-19-like model with age structure that has been calibrated with empirical contact data for eight countries, we find that the bounds lose their validity because population structure decreases the outbreak size, while the simplest of them, $\Omega=1-1/R_0^2$, remains a reasonable estimate.

\section{Theory}
We discuss the SIR model
\begin{align}
\label{eq:ode-s} \partial_t s &= -R_0 s j \\
\label{eq:ode-j} \partial_t j &= j(R_0 s -1)\\
\label{eq:ode-r} \partial_t r &= j.
\end{align}
Here, $s$ is the relative frequency of susceptibles in the system, $j$ is the relative frequency of infectious individuals and $r$ is the relative frequency of recovered (or removed) individuals, such that at all times
\begin{align}
    \label{eq:conserved-system-size}
    s+j+r = 1.
\end{align}
The basic reproduction number $R_0$ quantifies the average number of infectious offspring per infectious individual, in a completely susceptible population.
Note that without loss of generality, we scale time such that the outbreak starts at $t=0$ and measure it in units of the average infectious period $\tau$, which is equal to the mean generation time in this model (i.e.\ set recovery rate $\gamma = 1/\tau$ and $t=\tilde t /\tau$ with natural time $\tilde t$).

Kermack and McKendrick showed that using the chain rule ${\mathrm d r}/{\mathrm d t}=({\mathrm d r}/{\mathrm d s})({\mathrm d s}/{\mathrm d t})$, we have
\begin{align*}
    \frac{\mathrm d r}{\mathrm d s} = -\frac{1}{sR_0}
\end{align*}
such that
\begin{align}
    \label{eq:r-of-s}
    r(s) &= -\frac{\ln(s/s_0)}{R_0},\qquad \mathrm{and} \\
    \label{eq:s-of-r}
    s(r) &= s_0\exp(-R_0 r),
\end{align}
where $s_0$ is the initial frequency of susceptibles at $t=0$.

\begin{figure*}
    \centering
    \includegraphics[width=1\textwidth]{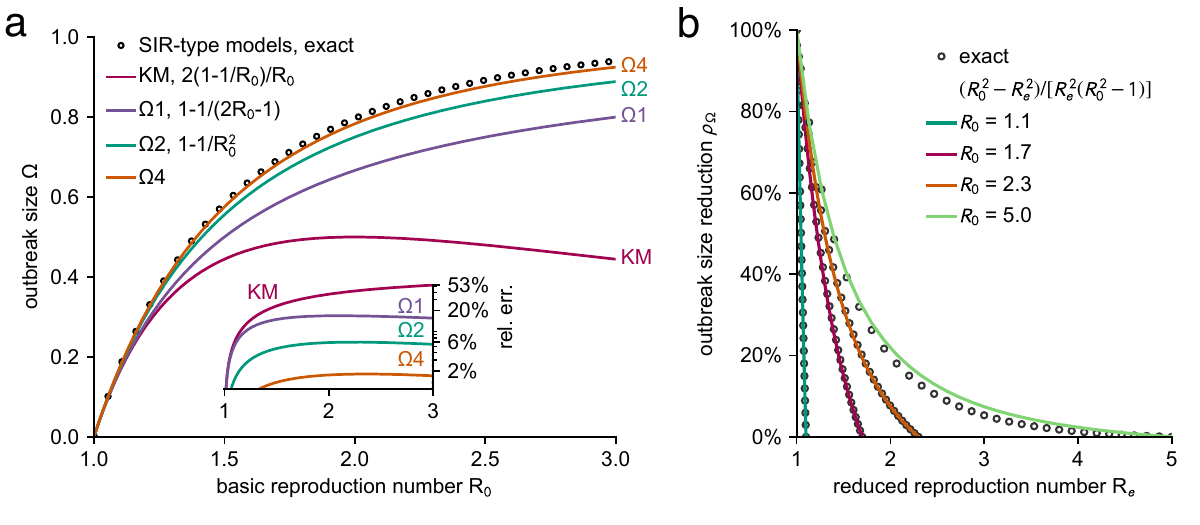}
    \includegraphics[width=1\textwidth]{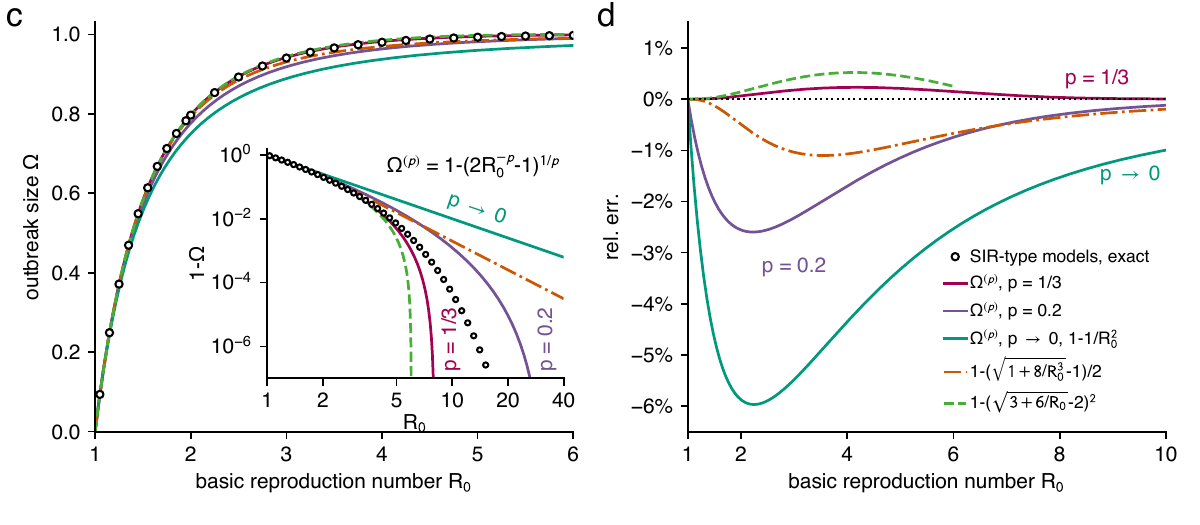}
    \caption{\textbf{(a)} SIR model final outbreak size, comparison of exact result, old approximation by Kermack and McKendrick Eq.~\eqref{eq:omega-old}, and new analytical approximations Eq.~\eqref{eq:omega-new} and Eq.~\eqref{eq:omega-new-2}. Inset: The relative error of Eq.~\eqref{eq:omega-new} is upper bounded by 6\% for $R_0>1$ with a maximum at $R_0=2.25$.
    Eq.~\eqref{eq:omega-new-2} is within 2\% of the exact result for $R_0>1$.
    \textbf{(b)}
    Relative outbreak size reduction for diseases with basic reproduction number $R_0$, given that mitigation measures led to an effective, reduced reproduction number of $1<R_e<R_0$. Shown here are both the exact result as well as the estimation Eq.~\eqref{eq:outbreak-size-reduction}.
    \textbf{(c)}
    Outbreak size as a function of the basic reproduction number for the bounds derived from inequalities between means, i.e., the power-mean result Eq.~\eqref{eq:omega-p} for three values of $p$, the lower bound Eq.~\eqref{eq:omega-lower} (dash-dotted line), and the upper bound Eq.~\eqref{eq:omega-upper-2} (dashed line). Inset: The final fraction of susceptibles $1-\Omega$ for the same curves on double-logarithmic axes.
    \textbf{(d)}
    Relative error of the curves shown in panel (c) with regard to the exact outbreak size. Positive values correspond to upper bounds and negative values to lower bounds.
    }
    \label{fig:comparison-base-case}
\end{figure*}

At the end of the outbreak, the dynamic system Eqs.~(\ref{eq:ode-s}-\ref{eq:ode-r}) approaches the stable state $\hat j = 0$ and $\hat s<1$ such that
\begin{align}
    \label{eq:s-hat-final}
    \hat s = 1-\hat r.
\end{align}
Equating Eq.~\eqref{eq:s-hat-final} and Eq.~\eqref{eq:s-of-r} leads to the final-size equations
\begin{align}
    \label{eq:final-size-eq-s}
    1 - \hat s &= -\frac{\ln(\hat s/s_0)}{R_0},\\
    \label{eq:final-size-eq-r}
    1 - \hat r &= s_0\exp(-R_0\hat r)
\end{align}
which are mutually equivalent.

Assuming that the outbreak always begins with a small number of infecteds and zero recovereds, such that $s_0\rightarrow 1$, and expanding Eq.~\eqref{eq:s-of-r} to second order for small outbreaks $r\ll 1$
gives
\begin{align}
    \label{eq:s-approx-old}
    s(r) = 1-R_0r +\frac{R_0^2r^2}{2} + O[(R_0r)^3].
\end{align}
Using this approximation in the final-size equation yields the outbreak size
\begin{align}
    \label{eq:omega-old}
    \Omega_{\mathrm{KM}} = \frac{2}{R_0}\left(1-\frac{1}{R_0}\right),
\end{align}
Kermack and McKendrick's original result. For $s\rightarrow0$, $\ln s \approx (1-s)\ln s$ (strictly speaking, the absolute value of the l.h.s.~is always greater than that of the r.h.s.). In Eq.~\eqref{eq:final-size-eq-s}, this approximation gives us the upper bound
\begin{align}
    \label{eq:omega-exp}
    \Omega_{\mathrm{exp}} = 1-\exp(-R_0)
\end{align}
of the exact outbreak size $\Omega$ with $\Omega_{\mathrm{exp}} \rightarrow \Omega$ for $R_0\rightarrow\infty$.

To approximate the epidemic's dynamics, Kermack and McKendrick used Eq.~\eqref{eq:ode-r}, Eq.~\eqref{eq:conserved-system-size} and Eq.~\eqref{eq:s-approx-old} to find the ODE
\begin{align}
    \label{eq:ode-r-closed}
    \frac{\mathrm dr}{\mathrm dt}
        &= 1- s(r) -r\\
        &= 1-s_0+(R_0s_0-1) r - \frac{s_0R_0^2r^2}{2} \nonumber{}
\end{align}
which is solved by a sigmoidal function and yields a closed-form expression for the time of maximum prevalence (see App.~\ref{sec:km-solution}).

\section{Results}
\subsection{Outbreak Size}

We can improve upon the result of outbreak size $\Omega_\mathrm{KM}$ by Kermack and McKendrick using the approximation
\begin{align}
    \label{eq:ln-approx}
    -\ln s \approx \frac{m}{2}\left(\frac{1}{s^{1/m}} - s^{1/m}\right), \qquad s\approx1, m>0
\end{align}
(see App.~\ref{sec:approximating-log-sqrt}). Together with the final-size equation Eq.~\eqref{eq:final-size-eq-s} and $s_0\rightarrow1$, the final fraction of susceptibles can then be approximated by
\begin{align*}
    \hat s = \left[z_{0}(m)\right]^m
\end{align*}
where $z_{0}(m)\in\mathbb R$ is the root of the polynomial
\begin{align}
    \label{eq:z-polynomial}
    0 = z^{m+1} - \frac{m}{2R_0} z^2 -z +\frac{m}{2R_0}
\end{align}
with $0<z_0<1$, if $m\in\mathbb N^+$. Therefore we have a sequence of approximations for the outbreak size
\begin{align*}
    \Omega_m = 1-\left[z_{0}(m)\right]^m.
\end{align*}
For $m=1$, we obtain $\Omega_1 = 1-1/(2R_0-1)$ and for $m=2$ we have
\begin{align}
    \label{eq:omega-new}
    \Omega_2 = 1-\frac 1 {R_0^2}.
\end{align}
While there exists a result for $m=3$, it is neither concise nor insightful, so we omit it here. For $m=4$, we find
\begin{align}
    \label{eq:omega-new-2}
    \Omega_4 &=
    1 -
    \frac
    {{3}^{1/3}}
    {27}
    \left(
        \frac
        {\left[
            \sqrt{3+81/R_0^2} - 9/R_0
        \right]^{2/3}-3^{1/3}
        }
        {\left[
            \sqrt{3+81/R_0^2} - 9/R_0
        \right]^{1/3}}
    \right)^4.
\end{align}
For $m>4$, the remaining polynomial is of degree five or higher after removing its trivial roots, so that a solution in radicals does not exist in general.

Fig.~\ref{fig:comparison-base-case}a shows the quality of the approximations, focusing on $\Omega_2$ and $\Omega_4$. The relative error of $\Omega_2$ with regard to the exact result is upper bounded by 6\% (the absolute error by 0.053, which is attained at $R_0\approx2.6$), decreasing again for larger values of $R_0$ (with a peak at $R_0\approx2.25$), because both $\Omega\rightarrow1$ and $\Omega_2\rightarrow1$ for $R_0\rightarrow\infty$. Note that strictly, $\Omega\geq\Omega_2$ due to the inequality of the approximation derived in App.~\ref{sec:approximating-log-sqrt}. In the whole range $R_0>1$, $\Omega_4$ lies within 2\% of the exact solution. Note that close to the epidemic threshold, the final fraction of susceptibles $\hat s=1-\Omega$ of the exact solution decays as $R_0^{-2}$, i.e.,
\begin{align*}
    \frac{\mathrm d\ln\hat s}{\mathrm d\ln R_0} = -\frac{R_0\left(1-\hat s\right)}{1-R_0\hat s} \rightarrow -2 \qquad \mathrm{for}\ R_0\rightarrow1,
\end{align*}
which follows from Eq.~\eqref{eq:final-size-eq-s} and $\hat s\approx1-2(R_0-1)$ (see App.~\ref{sec:coefficients}). The lower bound $\Omega_2$ corresponds to $\hat s=R_0^{-2}$, i.e., it continues this scaling to all values of $R_0$, while the exact solution decays faster for increasing $R_0$ (see inset of Fig.~\ref{fig:comparison-base-case}c).

In the limit of $m\rightarrow\infty$, the approximation of the logarithm becomes exact and $\Omega_m$ approaches the exact outbreak size $\Omega$. For large $m$ and large outbreaks, we can furthermore ignore the first term in Eq.~\eqref{eq:z-polynomial} and solve the remaining quadratic equation to arrive at the asymptotic result
\begin{align*}
    \Omega_m \approx 1-\exp(-R_0), \qquad m\gg R_0\gg 1,
\end{align*}
which is equal to Eq.~\eqref{eq:omega-exp}. In App.~\ref{sec:coefficients}, we further use the method of implicit functions to show that $\Omega_m$ has the same first-order coefficient as the exact solution $\hat s(R_0)$ for all $m>0$ and that the second order coefficient approaches the exact coefficient with relative error $1/(2m^2)$ for growing $m$.

Based on the approximation Eq.~\eqref{eq:omega-new} we can easily quantify the relative reduction in outbreak size by decrease in reproduction number, i.e.\ the relative number of cases spared from infection. Say a mitigation measure leads to a reduced reproduction number $1<R_e<R_0$. Then the relative reduction in outbreak size is
\begin{align}
    \label{eq:outbreak-size-reduction}
    \rho_{\Omega,2} &= 1-\frac{\Omega_2(R_e)}{\Omega_2(R_0)}=\frac{R_0^2-R_e^2}{R_e^2(R_0^2-1)}.
\end{align}
As shown in Fig.~\ref{fig:comparison-base-case}b, this relation gives a surprisingly accurate estimate of the actual reduction. For $R_0\leq2.3$, it is a lower bound on the exact reduction for all values of $R_e$, underestimating it by at most 1.4 percentage points, and for $R_0\leq5$ it deviates from the exact reduction by at most 2.4 percentage points. Eq.~\eqref{eq:outbreak-size-reduction} may be used to quickly assess the efficacy of, e.g.\ contact-reducing measures, because the reproduction number is proportional to the \emph{typical} number of contacts.\footnote{What \emph{typical} means depends on the structure of the system---for sufficiently homogeneous systems it refers to the mean number of contacts.} For a disease with $R_0=2.5$, reducing the number of contacts by 50\% would lead to a reduction of $\rho_{\Omega,2} = 57\%$ in the number of affected cases (exact: 58\%), but for a disease of $R_0=5$ doing so would only spare about 12.5\% of cases (exact: 10\%). Naturally, a reduction estimation that uses Eq.~\eqref{eq:omega-new-2} will give an even more accurate approximation and can be used for values $R_0>5$.

The approximation Eq.~\eqref{eq:ln-approx} is closely related to a family of classical inequalities between means, which can be used to find both lower and upper bounds on the outbreak size. For $s_0\rightarrow1$, the final-size equation Eq.~\eqref{eq:final-size-eq-s} can be written as
\begin{align}
    \label{eq:log-mean}
    L(1,\hat s) = \frac{1-\hat s}{-\ln \hat s} = \frac{1}{R_0},
\end{align}
where $L(a,b)=(a-b)/(\ln a-\ln b)$ is the logarithmic mean of two positive numbers $a$ and $b$ \cite{carlson_logarithmic_1972}. Hence, the final fraction of susceptibles $\hat s$ is the number whose logarithmic mean with unity is equal to $1/R_0$. While Eq.~\eqref{eq:log-mean} cannot be solved for $\hat s$ in terms of elementary functions, the logarithmic mean is bounded by other means for which this is possible, so that every inequality of the form $M\leq L$ yields a lower bound on $\Omega$ and every inequality $L\leq M$ yields an upper bound. For instance, the logarithmic mean is never smaller than the geometric mean $G=\sqrt{\hat s}$ \cite{carlson_logarithmic_1972}, which means that $\sqrt{\hat s}\leq 1/R_0$ and therefore $\Omega\geq1-1/R_0^2$, i.e., we recover Eq.~\eqref{eq:omega-new} together with the fact that it is a lower bound. Using the harmonic mean $2\hat s/(1+\hat s)\leq G$ instead yields $\Omega_1$.

A whole family of such results follows from the power mean $M_p=[(1+\hat s^p)/2]^{1/p}$. Setting $M_p=1/R_0$ and solving for $\hat s$, we find
\begin{align}
    \label{eq:omega-p}
    \Omega^{(p)} = 1-\left(2R_0^{-p}-1\right)^{1/p}
\end{align}
for $R_0\leq2^{1/p}$, and $\Omega^{(p)}=1$ otherwise. In the limit $p\rightarrow0$, the power mean approaches the geometric mean, so that $\Omega^{(p)}\rightarrow1-1/R_0^2$. The logarithmic mean is bounded from above by $M_{1/3}$ \cite{lin_power_1974}, and $p=1/3$ is the smallest exponent for which this is the case \cite{jameson_logarithmic_2019}, which means that
\begin{align}
    \label{eq:omega-upper}
    \Omega \leq \Omega^{(1/3)} = 1-\left(\frac{2}{\sqrt[3]{R_0}}-1\right)^3
\end{align}
is the sharpest upper bound in this family. Its relative error with regard to the exact result does not exceed 0.24\% for any $R_0>1$ (see Fig.~\ref{fig:comparison-base-case}c,d). For exponents $0<p<1/3$, Eq.~\eqref{eq:omega-p} is not a bound, and for $p=0.2$, for instance, we find that $\Omega^{(p)}$ lies below the exact outbreak size for $R_0<31.7$ and above it afterwards, with a relative error of at most 2.6\%.

Sharper results can be found from combinations of the geometric mean and the arithmetic mean $A=(1+\hat s)/2$. With $L\geq G^{2/3}A^{1/3}$ \cite{leach_extended_1983} and $L\leq(2G+A)/3$ \cite{carlson_logarithmic_1972}, we have
\begin{align}
    \label{eq:omega-lower}
    \Omega &\geq 1-\frac12\left(\sqrt{1+\frac{8}{R_0^3}}-1\right),\\
    \label{eq:omega-upper-2}
    \Omega &\leq 1-\left(\sqrt{3+\frac{6}{R_0}}-2\right)^2,\qquad R_0\leq6,
\end{align}
with maximum relative errors of 1.1\% and 0.5\%, respectively. Together, Eq.~\eqref{eq:omega-lower} and Eq.~\eqref{eq:omega-upper} confine the outbreak size to an interval whose width does not exceed 1.3\% of the exact value, which is attained at $R_0\approx3.7$. Note that the sequence $\Omega_m$ can be understood in the same picture, because Eq.~\eqref{eq:ln-approx} is the inequality $L\geq G$ applied to $1$ and $\hat s^{2/m}$.

We want to stress that these bounds are tight for the outbreak size, but not for the final fraction of susceptibles $\hat s=1-\Omega$. The exact $\hat s$ decays exponentially with increasing $R_0$, while the lower bounds on $\Omega$ imply $\hat s\leq1/R_0^2$ and, for large $R_0$, $\hat s\lesssim2/R_0^3$, i.e., a power-law decay. Consequently, Eq.~\eqref{eq:omega-new} and Eq.~\eqref{eq:omega-lower} overestimate $\hat s$ by more than a factor of two for $R_0>3.1$ and $R_0>4.7$, respectively, and the upper bounds on $\Omega$ underestimate it increasingly before they reach $\hat s=0$ (see inset of Fig.~\ref{fig:comparison-base-case}c).

\begin{figure*}
    \centering
    \includegraphics[width=1\linewidth]{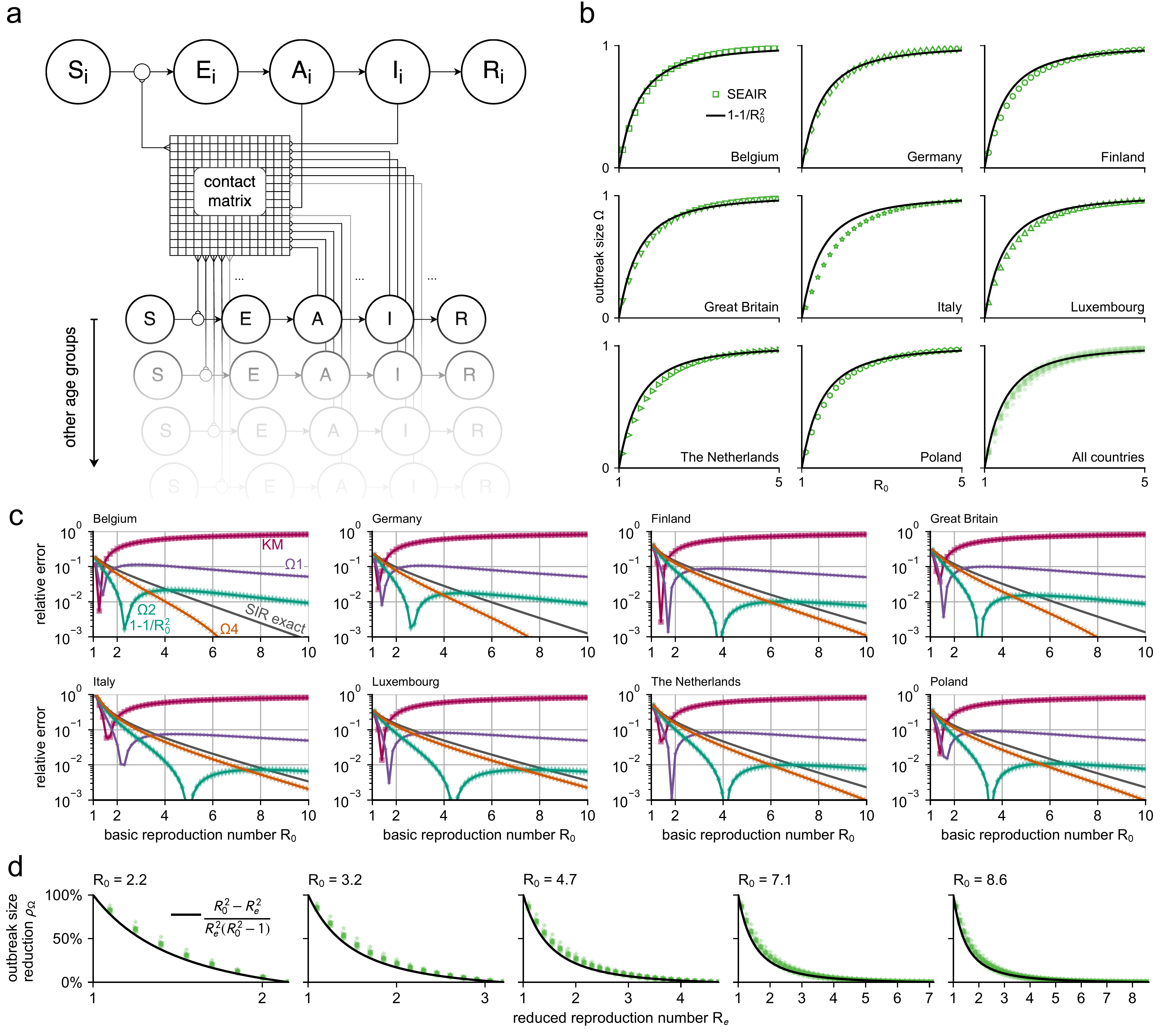}
    \caption{
    \textbf{(a)} Illustrative flowchart of the SEAIR-model given by Eqs.~(\ref{eq:seair-start}--\ref{eq:seair-end}). Susceptibles (S) may become latent infected (exposed E) upon contact with symptomatic (I) or asymptomatic (A) infectious individuals from any age group. Exposed individuals transition to asymptomatic infectious, symptomatic infectious and finally will be removed from the process (R in the diagram, $F$ in Eqs.~(\ref{eq:seair-start}--\ref{eq:seair-end})). The model implemented in this paper uses 15 age cohorts for eight countries, i.e.~consists of 75 equations of motion for each.
    \textbf{(b)}
    Comparison between outbreak sizes of model illustrated in panel (a) for eight different countries, compared to the heuristic Eq.~\eqref{eq:omega-new} derived in the main text.
    \textbf{(c)}
    Relative error between different outbreak size approximations and the final outbreak size shown in panel (b). Compared here are the numerical solution ``SIR exact'' of Eq.~\eqref{eq:final-size-eq-r}, Kermack and McKendrick's original result Eq.~\eqref{eq:omega-old}, as well as the new heuristics $\Omega_m$ for $m=1,2,4$ (see e.g., Eq.~\eqref{eq:omega-new} and Eq.~\eqref{eq:omega-new-2}).
    \textbf{(d)}
    Relative outbreak size reduction when the reproduction number has been reduced from $R_0$ to $R_e$ for all countries and five exemplary values of $R_0$. The solid line is the heuristic Eq.~\eqref{eq:outbreak-size-reduction}. Markers correspond to those used for countries in panel (b).
    }
    \label{fig:complicated-model}
\end{figure*}

Interestingly, in SIR-like models with a homogeneous population structure, the final outbreak size is independent of the infectiousness profile $A(\tau)$, that is the rate of infectious offspring at time $\tau$ after infection of the index case \cite{kermack_contributions_1927,diekmann_mathematical_2000}, so the results above hold even for more involved SIR-like models, for instance SEIR or SEAIR models (with added compartments exposed (E) and asymptomatic infectious (A), e.g.). If the population structure is inhomogeneous, however, the final outbreak size can be smaller than in the SIR model \cite{miller_epidemic_2007,miller_note_2012}, especially if the outbreak is dominated by a smaller group of high infectiousness (or contact behavior). Since Eq.~\eqref{eq:omega-new} underestimates the outbreak size of the homogeneous model, the two deviations have opposite signs, which is why one might expect that Eq.~\eqref{eq:omega-new} remains a reasonable estimate for population-structured models, albeit not a bound. We test this hypothesis by implementing a COVID-19-like model with an age-structured population of $M=15$ age groups, in which susceptibles may become latently infected upon contact with asymptomatic or symptomatic infectious individuals of any age group (see Fig.~\ref{fig:complicated-model}a, the equations of motion and all parameters are given in App.~\ref{sec:seair-model}). The contact structure is given by empirical contact matrices from the 2005 POLYMOD study for eight countries \cite{mossong_social_2008}, and the infection rate is calibrated by means of the spectral radius of the model's next-generation matrix such that the model's reproduction number is equal to $R_0$ \cite{diekmann_construction_2010}. Note that the additional compartments make the model more complex than the SIR model on purpose, because we want to demonstrate that such complexity does not influence the outbreak size.

The results are shown in Fig.~\ref{fig:complicated-model}b. We find that Eq.~\eqref{eq:omega-new} overestimates the outbreak size of the age-structured model for small values of $R_0$ and underestimates it for larger values, with a change of sign between $R_0\approx2.4$ and $R_0\approx5$, depending on the country. Comparing all heuristics for the outbreak size mentioned in this paper, none of them performs best over the whole range (see Fig.~\ref{fig:complicated-model}c). For very small values of $R_0$, the original result $\Omega_\mathrm{KM}$ approximates the actual outbreak size best (up to $R_0\approx1.3$--$1.7$), but rather quickly loses its validity entirely. It is followed by $\Omega_1$ in a small intermediate regime, by $\Omega_2=1-1/R_0^2$ from $R_0\approx1.7$--$2.9$ up to $R_0\approx3.2$--$7.3$, and by $\Omega_4$ for larger values of $R_0$, with the respective boundaries depending on the country. At $R_0=2$, the relative error of $\Omega_2$ has a median of 7\% over the eight countries (2\%--10\% for seven of them, with Italy being an outlier at 17\%), and it grows further toward the epidemic threshold.
All of the heuristics perform worst for the model calibrated with contact data from Italy, with $\Omega_2$ still giving the most reliable estimation nonetheless. The same comparison for the bounds derived from inequalities between means is shown in App.~\ref{sec:bounds-structured}.

We further test the validity of the heuristic Eq.~\eqref{eq:outbreak-size-reduction} for the outbreak size reduction $\rho_\Omega$, cf.~Fig.~\ref{fig:complicated-model}d. In general, we find that Eq.~\eqref{eq:outbreak-size-reduction} approximates the actual outbreak size reduction well. Over all countries, all five values of $R_0$, and all values of $R_e$, the median absolute deviation between Eq.~\eqref{eq:outbreak-size-reduction} and the actual reduction is one percentage point, and 79\% of all values lie within five percentage points (the maximum deviation is 16.5 percentage points). The heuristic mostly underestimates the actual $\rho_\Omega$, in particular in regions of $R_e$ that lead to a strong outbreak suppression, i.e., the regions of interest, which means that it is a conservative estimate of the benefit of mitigation measures. It is a lower bound on the actual reduction in all cases with $R_0\leq3.2$, and it never overestimates the actual reduction by more than one percentage point. Note that it performs comparably to the reduction computed from the exact outbreak size of the homogeneous model. For the individual values of $R_0$, the median absolute deviation of the heuristic lies between 0.5 and 4.5 percentage points, as compared to 2--4 percentage points for the exact homogeneous result, with the heuristic being slightly worse for $R_0=2.2$ and better for $R_0\geq4.7$.

\begin{figure*}
    \centering
    \includegraphics[width=\textwidth]{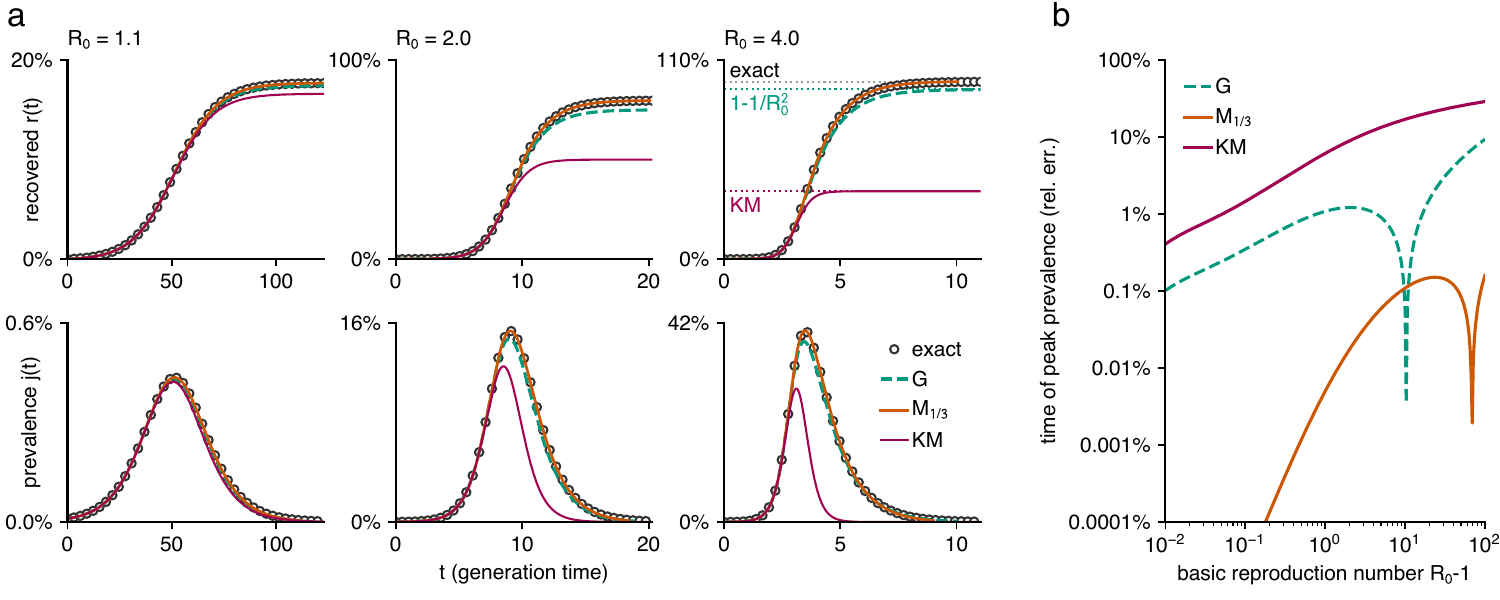}
    \caption{\textbf{(a)}
    Outbreak dynamics for three different epidemics, shown are the exact solution for Eqs.~(\ref{eq:ode-s}-\ref{eq:ode-r}), the new approximations Eqs.~(\ref{eq:r-of-u}--\ref{eq:t-of-r}) based on the geometric mean $G$ (i.e., $m=2$, dashed lines) and Eqs.~(\ref{eq:r-of-v}--\ref{eq:t-of-v}) based on the power mean $M_{1/3}$, and the original result by Kermack and McKendrick Eq.~\eqref{eq:sigmoid-solution-start}, all for $s_0=1-10^{-4}$.
    \textbf{(b)}
    Absolute value of the relative error of the approximated time of maximum prevalence on double-logarithmic axes. The sharp dips mark changes of sign of the error. Shown are the new approximations acquired by solving Eq.~\eqref{eq:solving-for-r-star} ($G$) and Eq.~\eqref{eq:solving-for-v-star} ($M_{1/3}$) and the original result by Kermack and McKendrick Eq.~\eqref{eq:sigmoid-time-of-inflection}, again for the same $s_0$. The relative error of the approximation based on $G$ is below 1.5\% for basic reproduction numbers $1<R_0\leq20$ and reaches 9\% at $R_0=101$, while the relative error of the approximation based on $M_{1/3}$ does not exceed 0.16\%. At $R_0=6$, the classical approximation deviates by 13\% from the true value. For smaller initial prevalence $1-s_0$, the relative errors of both approximations decrease.
    }
    \label{fig:comparison-dynamics}
\end{figure*}

\subsection{Temporal Evolution and Time of Maximum Prevalence}

We can apply the approximation of the logarithm Eq.~\eqref{eq:ln-approx} to the original ODE system to obtain some results about the epidemic's dynamics. Using Eq.~\eqref{eq:ln-approx} in Eq.~\eqref{eq:r-of-s} (with $m=2$ and $s_0\leq1$) and introducing the variable $u=\sqrt{s/s_0}$ we find
\begin{align}
    \label{eq:r-of-u}
    s = s_0u^2,\qquad r \approx \frac{1}{R_0}\left(\frac 1u - u\right),
\end{align}
where $u$ decreases monotonically from $u=1$ at $t=0$. Putting this in the first line of Eq.~\eqref{eq:ode-r-closed}, the right-hand side becomes a rational function of $u$, and separation of variables yields the solution
\begin{align}
    t(u) &= \int\limits_u^1 \mathrm dx\,
          \frac{1+x^2}{x\,q(x)} \nonumber{}\\
          \label{eq:t-of-r}
          &=\ln u + \sum_{k=1}^3 B_k \ln\left[\frac{1-u_k}{u-u_k}\right],
\end{align}
where $u_k$ are the three real roots of the cubic polynomial
\begin{align*}
    q(u) &= -R_0s_0u^3 + u^2 + R_0u - 1
\end{align*}
and the weights are given by
\begin{align*}
 B_k &= \frac{1+u_k^2}{u_k\,q'(u_k)}.
\end{align*}
Together with Eq.~\eqref{eq:r-of-u}, Eq.~\eqref{eq:t-of-r} is a closed-form parametric solution of the outbreak's temporal evolution. The outbreak ends at the root $\hat u$ of $q$ that lies in $(0,1)$, where $t$ diverges. For $s_0\rightarrow1$, the polynomial factorizes as $q(u)=-(R_0u-1)(u^2-1)$, such that $\hat u=1/R_0$ and $r\rightarrow 1-1/R_0^2$, consistent with Eq.~\eqref{eq:omega-new}.

In this approximation, the prevalence is $j(u) = 1-s_0u^2-(1/u-u)/R_0$. It assumes its maximum at the single positive root $u^*$ of
\begin{align}
    \label{eq:solving-for-r-star}
    2R_0s_0u^3 - u^2 - 1 &= 0,
\end{align}
which follows from $\mathrm dj/\mathrm du=0$. The time of maximum prevalence is therefore $t^*=t(u^*)$, which only requires the roots of two cubic polynomials.

The solution Eq.~\eqref{eq:t-of-r} inherits the error of the lower bound $\Omega_2$. A more accurate result can be found in the same way from any mean $M$ for which $(1-x)/M(1,x)$ is a rational function of a root of $x=s/s_0$, because the approximation $-\ln x=(1-x)/L(1,x)\approx(1-x)/M(1,x)$ then renders the right-hand side of Eq.~\eqref{eq:ode-r-closed} rational. For the power mean $M_{1/3}$, which led to the upper bound Eq.~\eqref{eq:omega-upper}, we introduce $v=(s/s_0)^{1/3}$ and find
\begin{align}
    \label{eq:r-of-v}
    s = s_0v^3,\qquad r \approx \frac{8\left(1-v^3\right)}{R_0(1+v)^3},
\end{align}
as well as
\begin{align}
    \label{eq:t-of-v}
    t(v) =-3\ln\left[\frac{2}{1+v}\right] + \sum_{k=1}^6 C_k \ln\left[\frac{1-v_k}{v-v_k}\right]
\end{align}
(see App.~\ref{sec:power-mean-time} for the derivation). Here, $v_k$ are the six roots of the polynomial
\begin{align}
    \label{eq:Q-polynomial}
    Q(v) &= R_0(1+v)^3\left(1-s_0v^3\right) - 8\left(1-v^3\right)
\end{align}
and the weights are given by $C_k = 24(1+v_k^2)/[(1+v_k)\,Q'(v_k)]$. The prevalence $j(v)=1-s_0v^3-r(v)$ takes its maximum at the single root $v^*\in(0,1)$ of
\begin{align}
    \label{eq:solving-for-v-star}
    R_0s_0v^2(1+v)^4 &= 8\left(1+v^2\right),
\end{align}
such that $t^*=t(v^*)$. As for the geometric mean, the outbreak ends at the corresponding bound on the outbreak size, i.e., at $\Omega^{(1/3)}$ for $s_0\rightarrow1$. An analogous solution based on the upper bound Eq.~\eqref{eq:omega-upper-2} is given in App.~\ref{sec:carlson-time}.

We show both a comparison of the outbreak's temporal evolution as well as time of peak prevalence in Fig.~\ref{fig:comparison-dynamics}. For the time of peak prevalence, both results outperform the classical approximation Eq.~\eqref{eq:sigmoid-time-of-inflection} over the entire tested range $1.01\leq R_0\leq 101$. While the relative error of Eq.~\eqref{eq:t-of-r} is below 1.5\% for $R_0\leq20$ and grows to 9\% at $R_0=101$, the relative error of Eq.~\eqref{eq:t-of-v} does not exceed 0.16\% in the whole range. At $R_0=5$, the recovered fraction $r(t)$ obtained from Eq.~\eqref{eq:t-of-v} deviates from the exact solution by at most 0.002, as compared to 0.04 for Eq.~\eqref{eq:t-of-r}, which reflects the errors of the respective outbreak sizes.

\section{Discussion}

We showed that the final-size equation of SIR-type models states that the logarithmic mean of unity and the final fraction of susceptibles is equal to $1/R_0$, so that classical inequalities between means yield closed-form lower and upper bounds on the outbreak size. The simplest of them is the lower bound $\Omega_2=1-1/R_0^2$ with a relative error of at most 6\%, which is also an element of a sequence of approximations $\Omega_m$ that we derived from an approximation of the natural logarithm and that approaches the exact result for increasing $m$. Sharper inequalities gave a lower bound with a relative error of at most 1.1\% and upper bounds with relative errors of at most 0.5\% and 0.24\%, which means that the outbreak size of the homogeneous model is confined to an interval whose width is about 1\% of its value.

Due to the simplicity of $\Omega_2$, we were also able to derive a heuristic for the relative reduction in outbreak size when the reproduction number is decreased from $R_0$ to $R_e$, for instance, due to the implementation of mitigation measures. In the homogeneous model, Eq.~\eqref{eq:outbreak-size-reduction} is a lower bound on the exact reduction for $R_0\leq2.3$ and deviates from it by at most 2.4 percentage points for $R_0\leq5$. In the age-structured model, the actual reduction is larger than in the homogeneous model, because population structure increases the benefit of a reduced reproduction number. Here, the heuristic mostly underestimates the reduction, with a median absolute deviation of one percentage point over all tested scenarios, and never overestimates it by more than one percentage point. For a disease with $R_0=5$, for instance, it predicts that halving the number of contacts spares 12.5\% of cases, while the actual reduction in the age-structured model lies between 14\% and 20\%, depending on the country. Hence, mitigation measures would be at least as effective as predicted, which makes the heuristic a cautious first estimate of their benefit.

We further used the same approximations of the logarithm to derive closed-form parametric solutions for the temporal evolution of an outbreak in the basic SIR model, each of which ends at the respective bound on the outbreak size. Based on the geometric mean, the time of maximum prevalence follows from the roots of two cubic polynomials with a relative error below 1.5\% for $R_0\leq20$, while the solution based on the power mean $M_{1/3}$ reduces this error to at most 0.16\% for $1.01\leq R_0\leq101$, at the cost of a polynomial of degree six. Both results improve upon the classical result of Kermack and McKendrick. While our solutions technically apply only to the basic SIR model, prior research \cite{heng_approximately_2020} has shown that more complex models can often be rescaled to align with the SIR framework, which suggests that the results derived in this paper may provide useful estimates even for models like the SEIR model.

Our results are subject to a number of limitations. Regarding the final fraction of susceptibles $\hat s=1-\Omega$, the bounds are tight for $\Omega$ but not for $\hat s$, because the exact $\hat s$ decays exponentially with increasing $R_0$ while the lower bounds on $\Omega$ only imply a power-law decay. Hence, $\Omega_2$ overestimates the final fraction of susceptibles by more than a factor of two for $R_0>3.1$ and should not be used to estimate how many individuals remain susceptible after outbreaks of diseases with large $R_0$.

Regarding population structure, all bounds were derived for homogeneous populations and lose their validity as bounds otherwise. In the age-structured model that was calibrated with empirical contact matrices from eight countries, the exact result of the homogeneous model overestimates the outbreak size by a median of 14\% at $R_0=2$. Here, $\Omega_2$ is not a lower bound, i.e., it overestimates the outbreak size by a median of 7\% at $R_0=2$ and underestimates it for larger values of $R_0$, with a change of sign between $R_0\approx2.4$ and $R_0\approx5$. The fact that $\Omega_2$ lies closer to the results of the age-structured model than the sharper bounds is therefore caused by two errors of opposite sign that partially cancel, i.e., the error of the approximation and the influence of the population structure, and we cannot expect a similar cancellation for other population structures. Nonetheless, the deviations are moderate in the regime that is relevant for many diseases. Note that we deliberately chose a model with latent, asymptomatic, and symptomatic compartments in order to demonstrate that this kind of complexity does not matter for the outbreak size. Indeed, the outbreak sizes we found by integrating the equations of motion coincide with the solution of the final-size equations of the corresponding multi-group model \cite{miller_note_2012}, which only depend on the contact matrix (see App.~\ref{sec:seair-model}), up to an absolute difference of $10^{-9}$. Consequently, the deviations from the results of the homogeneous model are caused by age-dependent mixing alone.

Additionally, the heuristic for the reduction in outbreak size assumes that all contacts are reduced by the same factor, and our analysis was limited to deterministic models. An open question remains regarding how well the heuristics perform in other infectious-disease models, for instance stochastic ones based on static or temporal networks. Our approach does not account for reinfection and partial immunity either, the influence of which should be studied in the future. Since the approximations of the logarithm we used in this paper are not restricted to epidemiological considerations, they might also be useful in other contexts.

In summary, we derived closed-form bounds on the final size of epidemic outbreaks in SIR-type models, a heuristic for its reduction under decreased reproduction numbers, and closed-form approximations of the temporal evolution of an outbreak. Due to their simplicity, these results may be useful for quick first estimates in situations where expertise in infectious-disease modeling is not readily available. However, such estimates describe well-mixed populations, and further research will be necessary to delineate the conditions under which they fail in structured populations. In particular, it would be interesting to find out whether similar closed-form bounds can be derived for the general age-structured case, where the final-size equation is replaced by a system of coupled equations, one for each population group \cite{miller_note_2012}.

\section*{Acknowledgments}
B.F.M.\ expresses his gratitude to M.\ Boche\'nska for inspiring discussions that led to the root argument of this paper. B.F.M.\ further thanks L.F.\ Hackl for noting that the approximation of the logarithm can be generalized, as well as O.~Diekmann, J.~Miller, D.~Brockmann, and S.~Funk for helpful comments and discussions regarding the results. B.F.M.\ is also grateful to S.~Lehmann, who provided the research environment in which the initial spark for this paper emerged.

\section*{Declaration of AI use}
The original version of this manuscript, including all research, code, and text, was produced by the author alone. It contained the sequence of approximations $\Omega_m$, the heuristic for the reduction in outbreak size, the comparison with the age-structured model, and a derivation of the temporal evolution that relied on an additional Pad\'e approximant, but no discussion of bounds based on inequalities between means. This version was subjected to adversarial reviews by large language models (LLMs). In the course of these reviews, the model Claude Fable 5.2 (Anthropic) found (i) that the final-size equation can be expressed in terms of a logarithmic mean, which yields the bounds on the outbreak size presented in this paper, and (ii) the closed-form solutions for the temporal evolution of an outbreak given in the main text and in App.~\ref{sec:power-mean-time} and App.~\ref{sec:carlson-time}. The author decided to include these findings because they are correct and both more elegant and more accurate than the original results. The corresponding parts of the text were written by Claude Fable 5.2, which also rewrote the abstract and the discussion, moved derivations to the appendix, and cleaned up and extended the code. The reviews further revealed an error in the numerical results of the age-structured model for the smallest value of $R_0$, which has been corrected. Hence, while the original manuscript contained research, code, and text by the author only, the final version contains original research, revised code, and rewritten text by LLMs. The author takes full responsibility for the content of this paper.

\section*{Data and Code Availability}
All code and data used and produced in this study can be found on \emph{Zenodo} \cite{maier_new_2025}.

\appendix
\section{Classical approximate solution by Kermack and McKendrick}
\label{sec:km-solution}
Eq.~\eqref{eq:ode-r-closed} is an ODE for $r(t)$ with solution
\begin{align}
\label{eq:sigmoid-solution-start}
    r(t) &= \frac{1}{R_0^2s_0}\left(\kappa+\lambda\
      \mathrm{tanh}\left\{\frac{\lambda t}{2}-\mathrm{artanh}\left[\frac{\kappa}{\lambda}\right]\right\}
      \right),\\
      \kappa &= R_0s_0-1, \nonumber\\
      \lambda &= \sqrt{\kappa^2+2s_0(1-s_0)R_0^2}, \nonumber
\end{align}
i.e.\ sigmoidal growth. The inflection time, i.e.~time of maximum prevalence is---for this approximation---given by
\begin{align}
    \label{eq:sigmoid-time-of-inflection}
    t^* = \frac{2}{\lambda}\mathrm{artanh}\left[\frac{\kappa}{\lambda}\right].
\end{align}

\section{Age-structured model}
\label{sec:seair-model}
The COVID-19-like model with an age-structured population of $M=15$ age groups follows the ODEs
\begin{align}
\label{eq:seair-start}
\partial_t S_i &= - \eta S_i \sum_{k=1}^M c_{ik}\frac{I_k + A_k/2}{N_k} \\
\partial_t E_i &= \eta S_i \sum_{k=1}^M c_{ik}\frac{I_k + A_k/2}{N_k} - \epsilon E_i\\
\partial_t A_i &= \epsilon E_i - \alpha A_i\\
\partial_t I_i &= \alpha A_i - \gamma I_i\\
\partial_t F_i &= \gamma I_i,
\label{eq:seair-end}
\end{align}
see Fig.~\ref{fig:complicated-model}a for an illustration. Here, $N_i$ is the size of age cohort $i$ and $c_{ik}$ is the number of contacts an average individual of cohort $i$ has to individuals of cohort $k$. In the following analysis, these matrices have been extracted from the 2005 POLYMOD study \cite{mossong_social_2008} using the R-package \emph{socialmixr} \cite{funk_socialmixr_2018}. Infectious individuals (symptomatic $I$ and asymptomatic $A$) are associated with infection rate $\eta$, with asymptomatic individuals only being half as infectious as symptomatic ones. The rate $\eta$ is calibrated by means of the spectral radius of the model's next-generation matrix such that the model's reproduction number is equal to $R_0$ \cite{diekmann_construction_2010}. We choose rates $\epsilon = 1\,\mathrm{day}^{-1}$, $\alpha = 1\,\mathrm{day}^{-1}$, and $\gamma=0.5\,\mathrm{day}^{-1}$, roughly in line with estimates for the SARS-CoV-2 variant ``Omicron'' \cite{maier_modeling_2023}. We initialize the system with all compartments equal to zero, besides $S_i(0) = (1-j_0) N_i$, $I_i(0)=j_0 N_i$ where $j_0 =10^{-13}$. Then we integrate the equations of motion until $\hat t=2\times10^4$ days, assigning $\Omega = \sum_iF_i(\hat t)/\sum_i N_i$ (we renamed the ``removed'' compartment to $F$, ``final'' to avoid confusion with the basic reproduction number $R_0$). The model has been implemented using the Python package \emph{epipack} \cite{maier_epipack_2021}.

The outbreak size of this model can also be found without integrating the equations of motion. Denoting as $\hat s_i$ the final fraction of susceptibles in age group $i$, the final-size equation of the homogeneous model is replaced by the system of equations \cite{miller_note_2012}
\begin{align}
    \label{eq:final-size-multi-group}
    \hat s_i = (1-j_0)\exp\left[-\eta\left(\frac1\gamma+\frac1{2\alpha}\right)\sum_{k=1}^M c_{ik}\left(1-\hat s_k\right)\right],
\end{align}
where $1/\gamma+1/(2\alpha)$ is the total infectiousness of an infected individual integrated over the course of their infection. Eq.~\eqref{eq:final-size-multi-group} only depends on the contact matrix and the calibrated infection rate $\eta$, but not on the latent period $1/\epsilon$ or on how the infectiousness is distributed over the asymptomatic and symptomatic stages. We solve it by fixed-point iteration and find that the resulting outbreak size $\Omega=\sum_iN_i(1-\hat s_i)/\sum_iN_i$ differs from the result of the numerical integration by an absolute value of at most $10^{-9}$ for all countries and all values of $R_0$.

\section{Approximating the logarithm}
\label{sec:approximating-log-sqrt}
Many approximations of the logarithm exist. Here, we illustrate one that is rarely used in this context. It is closely related to the classical inequality between the logarithmic and the geometric mean \cite{carlson_logarithmic_1972}, and the derivation below follows an answer on the \emph{Math Stack Exchange} \cite{yuan_approximating_nodate}.

\begin{figure*}
    \centering
    \includegraphics[width=0.8\textwidth]{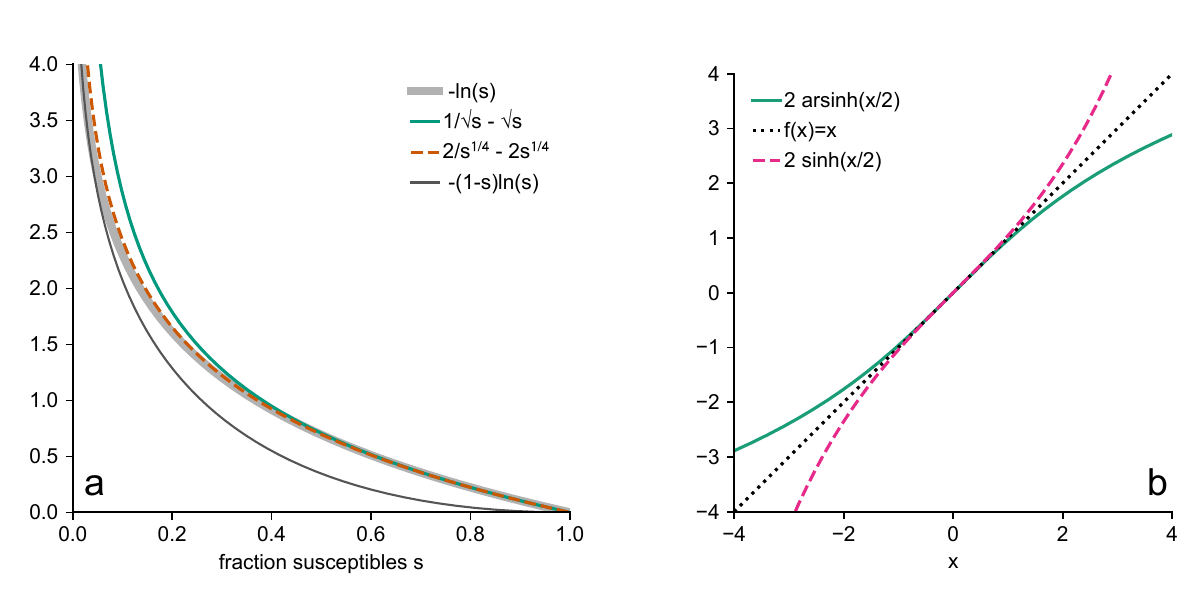}
    \caption{\textbf{(a)} Illustration of approximations for the natural logarithm (i) $-\ln(s)\approx 1/\sqrt{s} -\sqrt {s}$, (ii) $-\ln(s)\approx 2/\sqrt[4]{s} -2\sqrt[4]{s}$, and (iii) $-\ln(s) \approx -(1-s)\ln s$.
    \textbf{(b)} Illustration of $f(x)= 2\,\mathrm{arsinh}(x/2)\geq x$ for $x \leq 0$. }
    \label{fig:logapprox}
\end{figure*}

Take the function
\begin{align*}
    f(x) = 2\,\mathrm{arsinh}(x/2).
\end{align*}
From $\mathrm{arsinh}(x) = \ln(x+\sqrt{x^2+1})$ follows
\begin{align*}
    \ln(s) &= 2\,\mathrm{arsinh}\left(\frac 1 2 \left[\sqrt s - \frac 1 {\sqrt s}\right]\right)\\
           &= f\left(\sqrt s - \frac 1 {\sqrt s}\right).
\end{align*}
Furthermore,
\begin{align*}
    f(x) = x + \mathcal O(x^3)
\end{align*}
and as such
\begin{align*}
    \ln(s) \approx \sqrt s - \frac 1 {\sqrt s}
\end{align*}
for $s\approx 1$ (see Fig.~\ref{fig:logapprox}a).

Using $\ln(s^{2/m})=(2/m)\ln s$, we also have the general form of the approximation
\begin{align*}
    \ln s \approx \frac{m}{2}\left[{\sqrt[m]{s}} - \frac{1}{\sqrt[m]{s}}\right].
\end{align*}
This result can also be found from the leading term of the expansion in $1/m$
\begin{align*}
    {\sqrt[m]{s}} - \frac{1}{\sqrt[m]{s}}
    & = \frac{2}{m}\ln s + O\left(\frac{1}{m^3}\right),
\end{align*}
which implies that for sufficiently large $m$, the approximation becomes exact
\begin{align*}
    \lim_{m\rightarrow\infty}
        \frac{m}{2}\left[{\sqrt[m]{s}} - \frac{1}{\sqrt[m]{s}}\right] = \ln s.
\end{align*}
See Fig.~\ref{fig:logapprox}a for $m=4$.

In the main text we are interested in regions where $s \leq 1$, which means the argument $x$ of $f$ will be negative. The inverse of $f(x)$ is $2\mathrm{sinh}(x/2)=x+2(x/2)^3/3!+2(x/2)^5/5!+\dots \geq x$ for $x\geq 0$, thus $f(x)\leq x$ for $x\geq 0$. Because $f(x)$ is an odd function, we therefore have
\begin{align*}
    f(x) \geq x,\qquad x\leq0
\end{align*}
and, consequently
\begin{align}
    \ln(s) &\geq \sqrt s - \frac 1 {\sqrt s}, \nonumber{}\\
    -\ln(s) &\leq \frac 1 {\sqrt s} - \sqrt s \label{eq:log-approx-ineql}
\end{align}
for $0< s \leq 1$. For an illustration see Fig.~\ref{fig:logapprox}b. Eq.~\eqref{eq:log-approx-ineql} is equivalent to the statement that the logarithmic mean $(1-s)/(-\ln s)$ of $s$ and $1$ is greater than or equal to their geometric mean $\sqrt s$ \cite{carlson_logarithmic_1972}.

\section{Temporal evolution based on the power mean $M_{1/3}$}
\label{sec:power-mean-time}
The inequality $L\leq M_{1/3}$ corresponds to the approximation $-\ln x\approx8(1-v^3)/(1+v)^3$ with $v=x^{1/3}$, which is a rational function of $v$. With $x=s/s_0$ and Eq.~\eqref{eq:r-of-s}, this yields Eq.~\eqref{eq:r-of-v}. Differentiating $r$ with respect to $v$ and using $v^2(1+v)+1-v^3=1+v^2$, we find
\begin{align*}
    \frac{\mathrm dr}{\mathrm dv} = -\frac{24}{R_0}\frac{1+v^2}{(1+v)^4},
\end{align*}
so that separation of variables in the first line of Eq.~\eqref{eq:ode-r-closed} gives
\begin{align*}
    t(v) &= \int\limits_v^1 \mathrm dx\,
          \frac{24\left(1+x^2\right)}{(1+x)\,Q(x)}
\end{align*}
with $Q$ given by Eq.~\eqref{eq:Q-polynomial}. The integrand has simple poles at $x=-1$ with residue $48/Q(-1)=-3$ and at the six roots $v_k$ of $Q$ with residues $C_k$, so that a partial fraction decomposition leads to Eq.~\eqref{eq:t-of-v}. Four of the roots are complex and appear in conjugate pairs, which means that the sum in Eq.~\eqref{eq:t-of-v} is real.

For $s_0\rightarrow1$, the polynomial factorizes as $Q(v)=(1-v^3)[R_0(1+v)^3-8]$, i.e., all roots are known explicitly and the outbreak ends at $\hat v=2/\sqrt[3]{R_0}-1$, which corresponds to the outbreak size $\Omega^{(1/3)}$ given by Eq.~\eqref{eq:omega-upper}. Note that for $R_0>8$, the root $\hat v$ is negative, which means that the approximated fraction of susceptibles reaches zero at the finite time $t(0)$, where $r=8/R_0$. Afterwards, Eq.~\eqref{eq:ode-r-closed} reduces to $\mathrm dr/\mathrm dt=1-r$, so that $r$ approaches unity exponentially. The maximum prevalence is always reached before $t(0)$.

\begin{figure*}
    \centering
    \includegraphics[width=\textwidth]{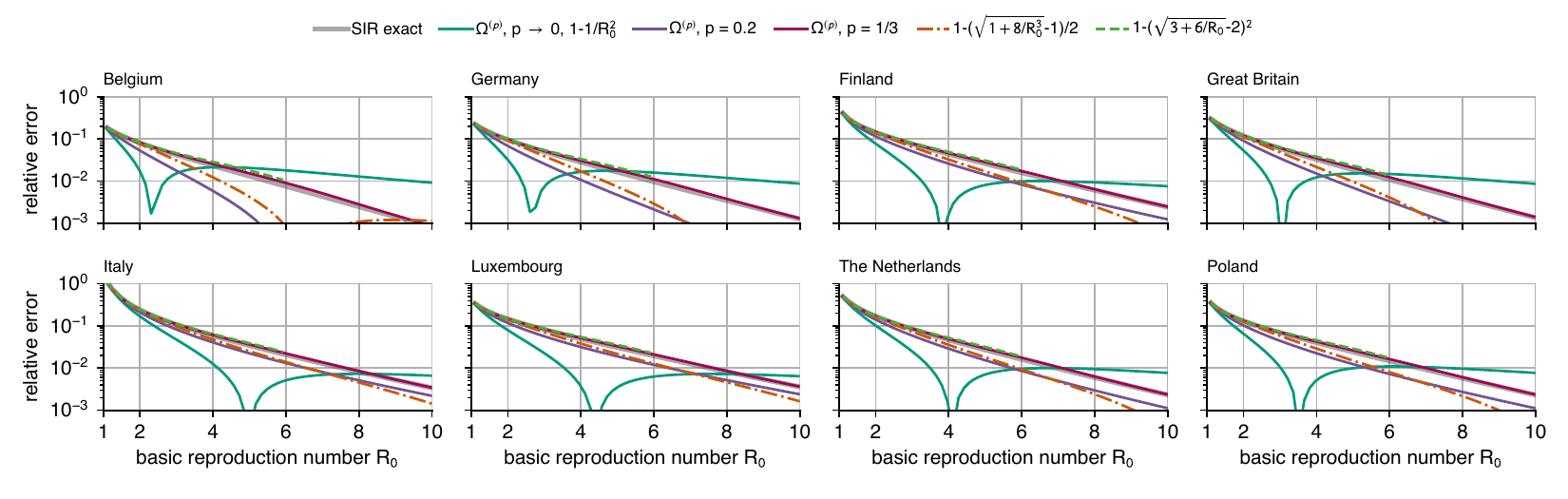}
    \caption{Absolute value of the relative error between the outbreak size of the age-structured model (see Fig.~\ref{fig:complicated-model}) and the exact outbreak size of the homogeneous SIR model, the power-mean result Eq.~\eqref{eq:omega-p} for three values of $p$, the lower bound Eq.~\eqref{eq:omega-lower}, and the upper bound Eq.~\eqref{eq:omega-upper-2}, for eight countries. The sharp dips mark a change of sign of the error.}
    \label{fig:bounds-structured}
\end{figure*}

\section{Temporal evolution based on the upper bound Eq.~(\ref{eq:omega-upper-2})}
\label{sec:carlson-time}
The inequality $L\leq(2G+A)/3$ that led to the upper bound Eq.~\eqref{eq:omega-upper-2} corresponds to the approximation $-\ln x\approx6(1-u^2)/(u^2+4u+1)$ with $u=\sqrt{x}$, which is a rational function of $u$. With $x=s/s_0$ we therefore have
\begin{align*}
    s = s_0u^2,\qquad r \approx \frac{6\left(1-u^2\right)}{R_0\left(u^2+4u+1\right)},
\end{align*}
and separation of variables in Eq.~\eqref{eq:ode-r-closed} yields
\begin{align*}
    t(u) &= \int\limits_u^1 \mathrm dx\,
          \frac{24\left(x^2+x+1\right)}{F(x)}\\
          &= \sum_{k=1}^6 A_k \ln\left[\frac{1-a_k}{u-a_k}\right],
\end{align*}
where $a_k$ are the six roots of the polynomial
\begin{align*}
    F(u) = \left(u^2+4u+1\right)\left[R_0\left(u^2+4u+1\right)\left(1-s_0u^2\right)-6\left(1-u^2\right)\right]
\end{align*}
and $A_k=24(a_k^2+a_k+1)/F'(a_k)$. Two of the roots are $a=-2\pm\sqrt3$, the remaining four are the roots of a quartic polynomial, and we find numerically that all of them are real. For $s_0\rightarrow1$, the outbreak ends at $\hat u=\sqrt{3+6/R_0}-2$, i.e., at the outbreak size given by Eq.~\eqref{eq:omega-upper-2}. The prevalence takes its maximum at the root $u^*\in(0,1)$ of
\begin{align*}
    R_0s_0u\left(u^2+4u+1\right)^2 = 12\left(u^2+u+1\right).
\end{align*}
For $R_0>6$, the approximated fraction of susceptibles reaches zero at the finite time $t(0)$ with $r=6/R_0$, after which $r$ approaches unity exponentially. For $s_0=1-10^{-4}$, the relative error of the time of maximum prevalence $t(u^*)$ is below 0.5\% for $1.5\leq R_0\leq101$, i.e., this approximation is more accurate than Eq.~\eqref{eq:t-of-r} but less accurate than Eq.~\eqref{eq:t-of-v}.

\section{Bounds from mean inequalities in the age-structured model}
\label{sec:bounds-structured}
We repeat the comparison of Fig.~\ref{fig:complicated-model}c for the bounds derived from inequalities between means, i.e., Eq.~\eqref{eq:omega-p}, Eq.~\eqref{eq:omega-lower}, and Eq.~\eqref{eq:omega-upper-2}, and show the results in Fig.~\ref{fig:bounds-structured}. As expected, the sharp upper bounds $\Omega^{(1/3)}$ and Eq.~\eqref{eq:omega-upper-2} cannot be distinguished from the exact outbreak size of the homogeneous SIR model, which means that they inherit its deviation from the age-structured model. The exact homogeneous result overestimates the outbreak size of the age-structured model by a median of 14\% at $R_0=2$ and of 7\% at $R_0=3$ over the eight countries, and reaches relative errors below 1\% only for $R_0\gtrsim6$--$8$. Since population structure decreases the outbreak size, the lower bounds lie closer to the results of the age-structured model than the upper bounds, and the least sharp bound $\Omega_2=1-1/R_0^2$ performs best for $R_0\lesssim5$, with a median relative error of 7\% at $R_0=2$ and a change of sign between $R_0\approx2.4$ and $R_0\approx5$. Consequently, in structured populations the error of all heuristics is dominated by the influence of the population structure and not by the quality with which they approximate the homogeneous result. The bounds derived in the main text should therefore only be considered bounds for the homogeneous model.

\section{Coefficients of the final-size equation's exact solution}
\label{sec:coefficients}

Because the final-size equation is transcendental, its solution $\hat s(R_0)$ cannot be written in terms of elementary functions, but we can expand it around $R_0=1$. Using the method of implicit functions, the final-size function
\begin{align*}
    F\left[\hat s(R_0), R_0\right] = R_0-R_0\hat s(R_0) + \ln \hat s(R_0)
\end{align*}
has properties
\begin{align*}
    F\left[\hat s(1), 1\right] &= 0,\\
    \hat s(1) &= 1.
\end{align*}
Then we can write down a second-order expansion around the root as
\begin{align*}
    \hat s(R_0) &= \hat s^*
                  + (R_0-1)\left(\frac{\mathrm d\hat s}{\mathrm d R_0}\right)^*\\
                 &\ \ \
                  +\frac 12 (R_0-1)^2 \left(\frac{\mathrm d^2\hat s}{\mathrm d R_0^2}\right)^*,
\end{align*}
where we take $(\cdot)^*$ as meaning ``at the root with values $R_0=1$ and $\hat s(R_0)=1$.'' Taking twice the total derivative of both sides of $F[\hat s(R_0), R_0]=0$ with respect to $R_0$ we can solve for the first derivative. Note that $\partial F/\partial\hat s$ vanishes at this point, because here the solution of interest intersects the trivial solution $\hat s=1$, which is why the first total derivative is fulfilled identically and the second one has two solutions. Choosing the nonzero solution and using $R_0=1$ and $\hat s(1)=1$, we find the coefficient
\begin{align*}
    \left(\frac{\mathrm d\hat s}{\mathrm d R_0}\right)^* = -2.
\end{align*}
Differentiating again and solving for the second derivative gives
\begin{align*}
    \left(\frac{\mathrm d^2\hat s}{\mathrm d R_0^2}\right)^* = \frac{16}3.
\end{align*}
Note that we also used the fact that the first derivative assumes value $-2$ at the root to arrive at the last equation.

We can now do the same for the approximated final-size equation
\begin{align*}
    G\left[\hat s(R_0), R_0\right] = R_0-R_0\hat s + \frac{m}{2} \left(\hat s^{1/m}-\hat s^{-1/m}\right).
\end{align*}
Differentiating $G[\hat s(R_0), R_0]=0$ twice lets us solve for the first derivative,  again finding
\begin{align*}
    \left(\frac{\mathrm d\hat s}{\mathrm d R_0}\right)^* = -2,
\end{align*}
which is equal to the exact result for all $m>0$. Differentiating a third time lets us solve for the second derivative, finding
\begin{align*}
    \left(\frac{\mathrm d^2\hat s}{\mathrm d R_0^2}\right)^* = \frac{16}3\left(1+\frac1{2m^2}\right)
\end{align*}
which approaches the exact value for $m\rightarrow\infty$. Again we used the fact that the first derivative assumes value $-2$ at the root of $G$ to arrive at the last equation.

\FloatBarrier
\bibliographystyle{naturemag}
\bibliography{main}

\end{document}